\pdfoutput=1
\documentclass[10pt,a4paper]{article}

\PassOptionsToPackage{table}{xcolor}
\PassOptionsToPackage{nopatch=footnote}{microtype}
\usepackage[numbers,sort&compress]{natbib}
\usepackage{newmoon}
\usepackage{tabularx,multirow,makecell,array,threeparttable,float}
\usepackage[section]{placeins}
\graphicspath{{./}}

\colorlet{loomInk}{nmink}
\colorlet{loomPrimary}{nmprimary}
\colorlet{loomSecondary}{nmchartd}
\colorlet{loomThird}{nmsuccess}
\colorlet{loomNote}{nmwarning}
\colorlet{loomMuted}{nmmuted}
\colorlet{loomCanvas}{nmsunken}
\setlist{nosep,leftmargin=2em}
\renewcommand{\arraystretch}{1.22}
\arrayrulecolor{nmink}
\titlespacing*{\section}{0pt}{15pt plus 3pt minus 2pt}{6pt}
\titlespacing*{\subsection}{0pt}{11pt plus 2pt minus 2pt}{4pt}
\titlespacing*{\paragraph}{0pt}{5pt plus 1pt minus 1pt}{.6em}

\nmsetup{project=LOOM,kind={Technical Report}}
\title{LOOM: A General-Purpose Data System Design for Pushing Verifiable Environments to the Capability Frontier}
\hypersetup{pdfauthor={Weijun Zeng, Jiani Li},pdftitle={LOOM: A General-Purpose Data System Design for Pushing Verifiable Environments to the Capability Frontier},pdfsubject={Technical Report · English},bookmarksopen=true,bookmarksopenlevel=1,bookmarksnumbered=true,bookmarksdepth=2,unicode=true}
\newcommand{\refkey}[2]{\href{https://arxiv.org/abs/#1}{#2}}
\newcommand{\refs}[1]{\mbox{\textcolor{nmprimary}{[#1]}}}
\newcommand{\bodytype}[2]{\linespread{1.0}\fontsize{#1bp}{#2bp}\selectfont}
\newcommand{\inlinehead}[1]{\textbf{#1.}\enspace}
\newcommand{\art}[4]{\begin{figure}[H]\centering
\includegraphics[width=#1\linewidth]{figures/#2.pdf}
\caption{#3}\label{#4}\end{figure}}
\makeatletter
\newcommand{\fronttitle}{%
 \thispagestyle{nmfirst}
 \noindent\begin{minipage}{\linewidth}
 \parindent=0pt\parskip=0pt
 \raisebox{-.32\height}{\nmlogo[31mm]}\hfill
 {\nm@small\color{nmmuted}\textbf{LOOM}\enspace\textcolor{nmindigo300}{/}\enspace Technical Report\par}
 \vskip 6.5pt{\color{nmink}\hrule height 1.3pt}\vskip 8pt
 {\centering\nm@headfont\linespread{1.0}\fontsize{16.9}{19.4}\selectfont LOOM: A General-Purpose Data System Design for\\Pushing Verifiable Environments to the Capability Frontier\par}
 \vskip 8pt{\color{nmink}\hrule height .5pt}\vskip 5pt
 {\centering\small\color{nmink}\textbf{\loomAuthors}\par\vskip1pt{\sffamily\small\color{nmmuted}\loomAffiliation\par}\vskip2pt{\sffamily\footnotesize\color{nmmuted}Code:\enspace\href{https://github.com/newmoon-ai/loom}{\texttt{github.com/newmoon-ai/loom}}\enspace·\enspace\href{https://github.com/newmoon-ai/repo2env}{\texttt{github.com/newmoon-ai/repo2env}}\par}}
 \end{minipage}\par\vskip 4pt}
\makeatother

\newcommand{\loomAuthors}{Weijun Zeng\qquad Jiani Li}
\newcommand{\loomAffiliation}{NewMoon AI}

\begin{document}
\fronttitle
 \pdfbookmark[1]{Abstract}{abstract}
 \begingroup\parindent=0pt\parskip=3.5pt
 {\centering\bfseries\sffamily\large Abstract\par}
 \bodytype{9.65}{11.95}
 Agents increasingly handle end-to-end engineering tasks throughout model development, from data preparation and environment setup to training and evaluation. What agents can learn from execution feedback depends on what we can verify. Most pipelines for generating verifiable data tie an environment, a task generator, and a grader to a particular capability or benchmark. This limits reuse. Mining only historical records further restricts the tasks we can derive from real environments. Expanding the range of verifiable capabilities is thus central to building agent training data.

We present \textbf{LOOM}, a general-purpose data system for verifiable tasks. LOOM separates execution environments, synthesis steps, and task definitions so that agents can build environments, generate tasks, and verify them at scale. The environment pipeline turns each GitHub repository into a Super Docker image that can restore multiple revisions. Once validated offline, this image can support many tasks. All task types share the same synthesis and verification process. Agents analyze a target capability or benchmark and encode its criteria in a versioned evaluation adapter that defines the deliverable, verification conditions, and quality requirements. Environments and task definitions form the warp and weft of LOOM. Existing adapters can search a new repository for suitable tasks. Adding a capability requires only a new adapter.

We instantiate LOOM for repository-level software engineering with ten adapters, including bug repair, feature development, repository refactoring, dependency migration, and test engineering. In a paired study of 1,000 repositories, Super Docker raised continuous offline build coverage through month~24 from \textbf{32.0\% to 82.1\%} relative to images prepared only for the latest commit. We delivered \textbf{1,284 verifiable tasks} from 358 repositories across nine programming languages. Based on DeepSeek V4.1 Flash usage, model calls cost an estimated \$0.067 per repository to write and revise build recipes and \$1.51 per task for synthesis, or \$1.57 including solver trials. We also designed \textbf{LoomBench}, a multilingual evaluation set that holds out repository families to assess all ten capabilities on unseen projects.
\par
 \endgroup
\begingroup\setlength{\intextsep}{6pt}\captionsetup{skip=4pt}
\art{1}{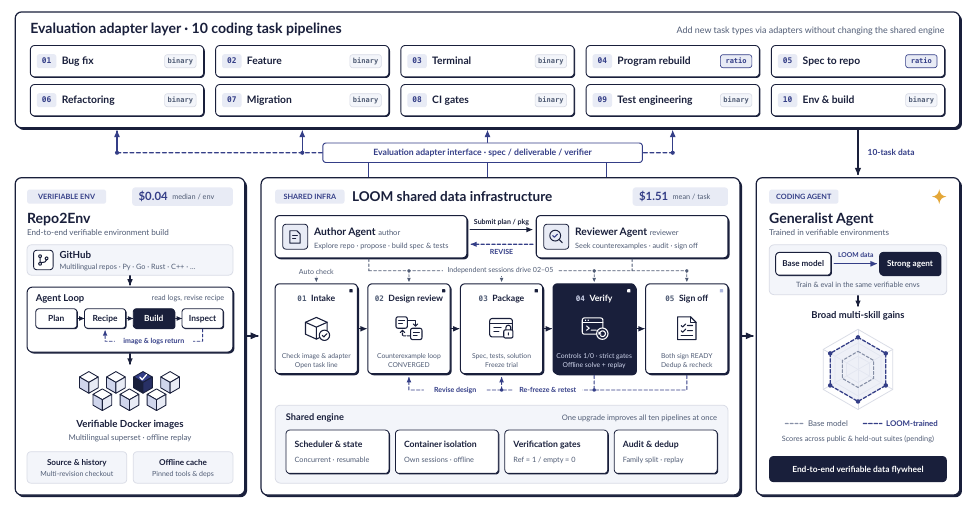}{\textbf{LOOM overview.} End-to-end flow from GitHub repositories through verifiable environments (Repo2Env), shared task synthesis infrastructure (LOOM), and ten evaluation adapters to generalist coding-agent training. Reported model-call costs show the median per repository (\$0.04) and mean per delivered task (\$1.51), excluding compute and storage.}{fig:teaser}
\endgroup
\clearpage
\bodytype{10.55}{14.9}
\section{Introduction}
Migrating a warehouse service from version~4 of the Go web framework Echo to version~5 requires preserving its HTTP responses. Comparing responses alone would accept the original service unchanged. The evaluator must also establish that the service actually uses the routing and parameter binding logic in Echo~v5. With the same Echo revision and execution environment, we can ask an agent to reconstruct a route matcher from input--output examples, write regression tests for parameter parsing, or catch routing errors in continuous integration (CI).

A single repository can provide training signals for many engineering skills if each has an executable criterion for success. Most approaches to constructing repository-level tasks focus on one kind of task~\refs{\refkey{2310.06770}{1}--\refkey{2504.21798}{3}}. They couple environment setup, task generation, and grading in a dedicated pipeline. Extending them to a new capability often duplicates work even when the runtime and quality checks are much the same.

We propose \textbf{LOOM}, a general-purpose data system for verifiable tasks. LOOM maintains environments, synthesis steps, and task definitions separately. The environment pipeline packages the toolchains and dependencies of multiple repository revisions in a single Super Docker image and validates it offline for reuse. Every task goes through five stages of shared infrastructure. Agents design a candidate, implement it, package it, run trials, then review, revise, and deliver it. An evaluation adapter specifies what the solver sees, what it must submit, and how to verify the result. A new repository can use existing adapters, and a new task type can use existing environments and synthesis procedures.

In a paired study of 1,000 repositories, prefetching historical dependencies increased the number that built offline at every monthly sample through month~24 from 320 to 821. Total archive size grew by 18.8\%. In the synthesis study, LOOM delivered 1,284 tasks across 358 repositories and nine programming languages. For 1,197 tasks, at least one solution trajectory passed every check and reproduced the same outcomes on regrading. To investigate whether these trajectories support generalization across tasks, we designed LoomBench to complement seven public benchmarks with evaluation across all ten task types.

\section{Related Work}
\paragraph{Task collection and environment reuse.}
SWE-bench~\refs{\refkey{2310.06770}{1}} pairs each GitHub issue with a pull request and evaluates patches on tests added or modified by the pull request and on related regression tests. Subsequent work automated collection and environment construction~\refs{\refkey{2505.20411}{2}, \refkey{2602.09892}{8}--\refkey{2603.13023}{12}}. SWE-rebench V2~\refs{\refkey{2602.23866}{7}} reuses installation and test procedures within a repository. SWE-smith~\refs{\refkey{2504.21798}{3}} injects different faults into a shared environment to generate multiple repair tasks. LOOM stores dependencies for multiple revisions in a parent image and records offline validation results per commit. Different task types can start from any suitable validated revision.

\paragraph{Task definitions and verification criteria.}
Prior work covers feature development~\refs{\refkey{2505.16975}{14}, \refkey{2602.10975}{15}}, long-horizon engineering~\refs{\refkey{2607.07946}{16}}, and terminal operations~\refs{\refkey{2601.11868}{17}--\refkey{2601.16443}{19}}. Even tasks that require building software from scratch differ in the information available to the solver and the evidence used for grading. ProgramBench~\refs{\refkey{2605.03546}{20}} supplies an executable and documentation, then compares the behavior of the submitted program with that of the reference. NL2Repo-Bench~\refs{\refkey{2512.12730}{21}} supplies only a natural language specification and evaluates the generated repository with the original tests. LOOM describes these inputs, deliverables, and criteria in evaluation adapters so that the same synthesis process can serve different tasks.

\paragraph{Verification reliability and quality control.}
Audits of SWE-bench have found issues that disclose solutions and patches that pass tests without resolving the issue~\refs{\refkey{2410.06992}{23}--\refkey{2506.09289}{25}}. Across five terminal benchmarks, 323 of 1,968 tasks (16\%) allowed a model to pass without achieving the objective~\refs{\refkey{2606.08960}{28}}. SWE-rebench V2~\refs{\refkey{2602.23866}{7}} filters underspecified issues during collection. SWE-Universe~\refs{\refkey{2602.02361}{9}} checks that the verifier executes the target code. LOOM runs trials and repeats verification before delivery. Each adapter defines the controls and their expected outcomes.

\clearpage
\bodytype{10.28}{14.05}
\section{System Design}
\subsection{Overview}
LOOM generates verifiable tasks at scale by combining reusable repository environments with task definitions for different capabilities (Figure~\ref{fig:overview}). Starting from a GitHub repository's history, the environment pipeline packages toolchains and dependencies for multiple revisions in a Super Docker image. It records offline validation results for each commit. An agent analyzes the target capability or benchmark and encodes the execution requirements, expected deliverable, and verification criteria in a versioned evaluation adapter.

\art{1}{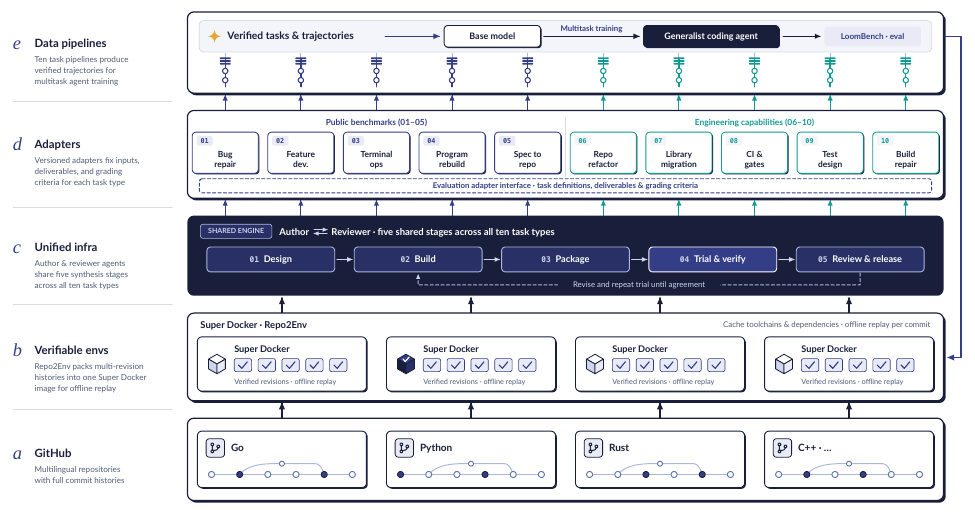}{\textbf{System architecture.} From bottom to top, LOOM builds verifiable multi-revision environments (b) from GitHub histories (a), runs shared task synthesis infrastructure (c) configured by versioned evaluation adapters (d), and produces multi-capability data pipelines for coding-agent training (e). The right loop evaluates agent rollouts back inside the verifiable environments (b).}{fig:overview}

The synthesis infrastructure compares adapter requirements with validation records. It excludes known incompatibilities and tests unresolved conditions during trials. In the Echo example, a migration task checks that the new framework handles requests while preserving the original interface. A test engineering task checks whether submitted tests detect routing errors. Both use the same environment and the same five stages of candidate design, implementation, packaging, trials, and final review and delivery.

A solver agent follows the public instructions in the initial workspace. An isolated evaluator grades its submission with a hidden verifier. Once the final submission passes verification, the corresponding trajectory can support multitask fine-tuning to improve generalization across repositories and tasks.

\subsection{Super Docker and Environment Reuse Across Revisions}
Git can restore source files and dependency declarations, but an offline environment may lack the packages they specify. For example, \texttt{ruby/base64} once required RDoc version 6.11 or earlier. A later commit \href{https://github.com/ruby/base64/commit/3a4f553528af9c381a1caecebd7844a986773c7b}{removed this upper bound}. An image that caches only a newer RDoc cannot install the dependencies of the earlier revision offline.

LOOM uses Repo2Env to build a parent image, \textbf{Super Docker}, for each repository. It stores the repository history, toolchains, and cached dependencies for multiple revisions. Tasks share the parent image and restore their target revisions in separate workspaces.
\clearpage
\bodytype{10.65}{15.20}
\art{1}{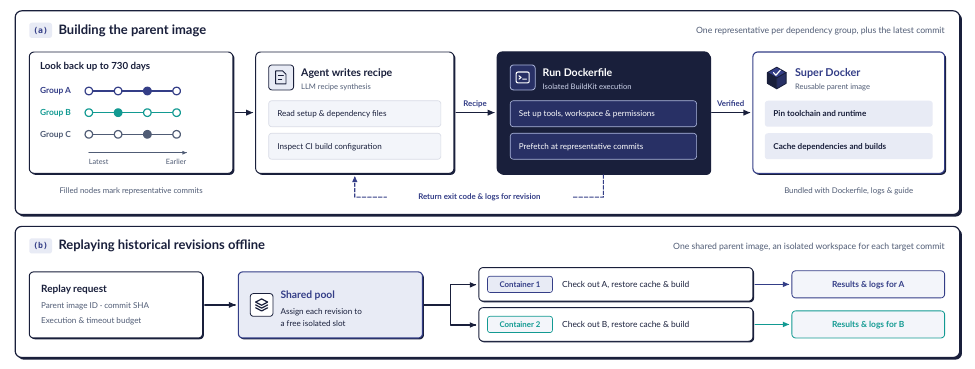}{\textbf{Supporting multiple revisions in one parent image.} (a) The builder prefetches dependencies for a representative commit from each group. An agent revises the recipe using build feedback. (b) The scheduler assigns replay requests by target commit. Containers share the parent image and isolate their workspaces.}{fig:environment}

\paragraph{Dependency groups.}
Repo2Env walks backward along the mainline from the latest commit at collection time. It groups commits by dependency declarations, lockfiles, and toolchain configurations. To reduce duplicate downloads, the builder prefetches dependencies for one representative commit per group. It also prepares the latest commit if it was not selected.

\paragraph{Writing and revising the recipe.}
An agent writes a build recipe using installation instructions, dependency files, and CI configurations. The builder generates and runs a Dockerfile, then returns the exit code and logs to the same agent. The agent can supply missing dependencies, adjust the toolchain, or correct commands before requesting another build (Figure~\ref{fig:environment}a). LOOM archives the image with its Dockerfile, logs, and usage instructions.

\paragraph{Offline replay.}
The representative commits determine which resources to prefetch. Each replay uses the source of the requested commit. The system checks it out in a fresh container with networking disabled, restores dependencies from the cache, and runs the build steps in the recipe (Figure~\ref{fig:environment}b). It records build and test outcomes separately for each commit. Section~5 measures historical reach using continuous offline build coverage (Figure~\ref{fig:env5}).

\paragraph{Validation for task synthesis.}
The full protocol runs the test suite twice on each mainline commit within the lookback window. If both runs finish and agree on every test, a reproducible assertion failure can itself suggest a repair task. An agent independent of the build repeats a sample of runs using only the image and instructions, prioritizing commits omitted from prefetching. The builder supplies any missing dependencies and repeats validation. Task authors select starting revisions from the resulting records.

\subsection{Shared Task Synthesis Infrastructure}
In the migration task from the introduction, the solver moved the warehouse service to Echo~v5 and passed all existing tests. Yet an order request with a mixed-case media type produced different results. The old service rejected the request, whereas the migrated service created an order. This discrepancy violated the requirement to preserve parameter binding behavior.

Every task type requires agreement between the instructions and the verifier. Each critical requirement needs a corresponding check, and the solver must be able to infer each graded constraint from the instructions and initial workspace. LOOM organizes synthesis into five shared stages (Figure~\ref{fig:loom33}). The same two agents act as author and reviewer throughout design, implementation, packaging, trials, and final review and delivery.
\clearpage
\bodytype{10.1}{13.45}
\art{1}{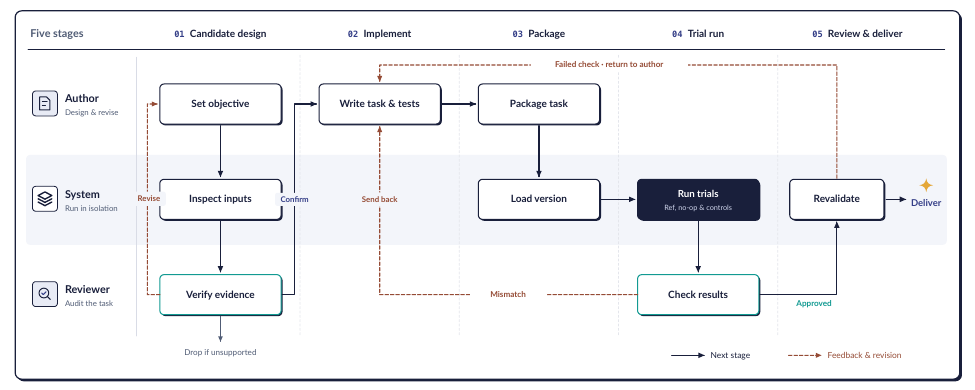}{\textbf{Shared task synthesis infrastructure.} The author and reviewer each retain their own context from design through delivery. Dashed arrows mark returns for revision.}{fig:loom33}

\paragraph{Candidate design and review.}
The author proposes a task based on repository history, interface contracts, and existing tests, explaining how to verify each requirement. The reviewer independently inspects the supporting evidence. If the public materials leave the intended behavior unclear, the author supplies missing context or revises the instructions. The system discards candidates whose completion criteria remain ambiguous.

\paragraph{Implementation and control trials.}
The author packages the instructions, initial workspace, reference solution, and hidden verifier. The infrastructure loads the package in isolation and runs both the reference solution and an unchanged submission. The reference must pass all checks. The unchanged submission may pass existing tests but must fall short of full credit. In the warehouse example, checking whether Echo~v5 handles requests distinguishes these two controls yet misses changes in parameter binding.

\paragraph{Revision and revalidation.}
The author also constructs counterexamples for individual constraints as specified by the adapter. The reviewer examines trial records to determine whether the verifier detects each discrepancy. If a check misses a critical behavior or requires an incidental feature of the reference implementation, the reviewer returns the relevant submissions and execution records to the author. The author revises the package, and the system reloads and retests it until review succeeds or synthesis stops. Before delivery, the system restores the task from the archived image and repeats verification.

\paragraph{Solving and regrading.}
Once the task version is fixed, a solver sees only the public instructions and initial workspace. After grading a submission, the evaluator restores it in a fresh workspace, grades it with the same verifier version, and compares outcomes check by check. Agreement establishes repeatability. Assessing whether the checks capture the intended task still requires examining the public requirements and trial records.

Improvements to trials and revalidation apply across task types. The adapter defines which behaviors to test and how to construct controls for each type (Section~3.4).

\begingroup
\definecolor{loomTeal}{HTML}{116862}
\setlength{\intextsep}{7pt plus 1pt minus 1pt}
\subsection{Evaluation Adapters}
The migration task requires the warehouse service to bind request parameters through Echo~v5. A refactoring task asks callers to use the same logic outside the framework. Both tasks start from one input image, but their starting code and verification methods depend on the objective (Figure~\ref{fig:adapt}).

LOOM maintains a versioned \textbf{evaluation adapter} for each task type. It specifies execution requirements, materials visible to the solver, and verification methods. The infrastructure screens repository revisions against these requirements. The author and reviewer consult the same adapter when designing the task and assessing trials.

\paragraph{Starting from a public benchmark.}
An agent extracts the solving conditions and criteria from benchmark instructions and evaluation code. Consider route matching. In a ProgramBench task, the solver can run the original program, and the evaluator compares its route choices with those of the reconstructed program. In an \mbox{NL2Repo-Bench} task, an independent driver checks a routing library against its public specification.
\clearpage
\bodytype{10.1}{13.55}\setlength{\intextsep}{5pt}\captionsetup{skip=3.5pt}
\art{1}{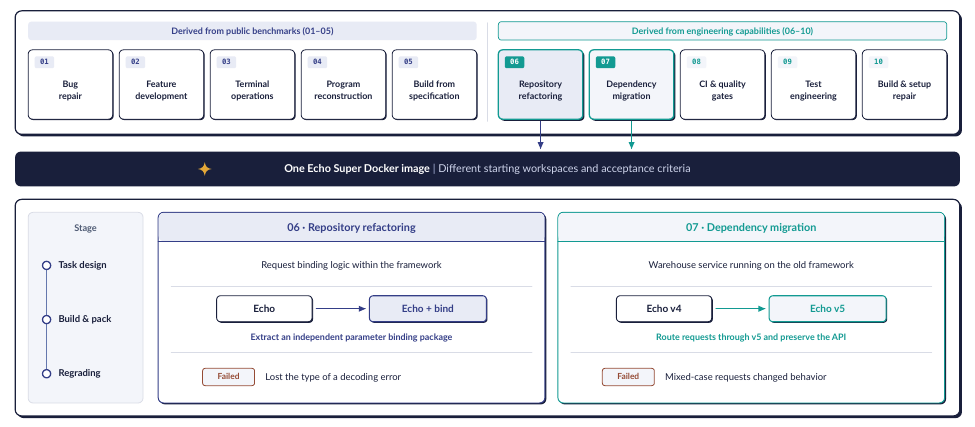}{\textbf{Evaluation adapters in task synthesis.} The first five task types draw on seven public benchmarks. The other five derive directly from engineering capabilities (Table~\ref{tab:cases}).}{fig:adapt}

\paragraph{Starting from an engineering capability.}
An agent identifies the behavior that demonstrates completion and designs controls around it. A new package containing a copy of the binding logic may build independently even while Echo still uses its original implementation. To test whether Echo calls the new package, the evaluator substitutes an implementation with the same interface but different behavior and checks that the original API reflects the change.

\begin{table}[H]
\centering
\caption{\textbf{Ten adapter examples.} The feature task uses \texttt{gorilla/handlers}. The other nine use one Echo image.}
\label{tab:cases}
\begingroup\bodytype{8.85}{10.6}
\renewcommand{\arraystretch}{1.105}
\setlength{\tabcolsep}{3pt}\setlength{\aboverulesep}{0pt}\setlength{\belowrulesep}{0pt}
\begin{tabularx}{\linewidth}{>{\raggedright\arraybackslash}p{.174\linewidth}>{\raggedright\arraybackslash}p{.167\linewidth}>{\raggedright\arraybackslash}p{.199\linewidth}>{\raggedright\arraybackslash}X}
\rowcolor{nmink} \textcolor{white}{\textbf{Task type}} & \textcolor{white}{\textbf{Basis}} & \textcolor{white}{\textbf{Example}} & \textcolor{white}{\textbf{Key criterion}}\\
Bug repair & \textcolor{nmprimary}{SWE-bench suite} & Clear stale headers & Fresh and reused contexts yield the same headers.\\
\rowcolor{nmprimary!5!white} Feature development & \textcolor{nmprimary}{DeepSWE} & Log requests & Logs meet the contract with compression enabled.\\
Terminal operations & \textcolor{nmprimary}{Terminal-Bench 2.1} & Audit routes & Each request maps to the service version then active.\\
Reconstruction & \textcolor{nmprimary}{ProgramBench} & Rebuild a route checker & The tool selects the same route as the reference.\\
From specification & \textcolor{nmprimary}{\mbox{NL2Repo-Bench}} & Build a routing library & Routes and middleware order match the specification.\\
\arrayrulecolor{nmprimary!40!white}\midrule
\rowcolor{loomTeal!6!white} Refactoring & \textcolor{loomTeal}{Decoupling} & Extract the binder & The package builds alone and the original API uses it.\\
Migration & \textcolor{loomTeal}{Dependency swap} & Migrate a service & The new framework serves the original API.\\
\rowcolor{loomTeal!6!white} CI and quality gates & \textcolor{loomTeal}{API contracts} & Add a route check & It accepts valid refactors and flags priority errors.\\
Test engineering & \textcolor{loomTeal}{Regression tests} & Test routing & Tests accept valid variants and catch ordering errors.\\
\rowcolor{loomTeal!6!white} Build repair & \textcolor{loomTeal}{Offline builds} & Fix a release pipeline & Releases build offline with no prior module cache.\\
\arrayrulecolor{nmink}\bottomrule
\end{tabularx}
\endgroup
\end{table}

\paragraph{Reuse across repositories.}
For Nokogiri, a Ruby library, the same adapter tests separation of query compilation from execution by replacing the compiler and checking that the search API uses its output.
\endgroup

\bodytype{10.1}{13.55}
\subsection{Extension and Evolution}
\paragraph{Improving shared infrastructure.}
We replay failed trials and revalidation runs to identify common checks. If a missing dependency prevents a verifier from starting, the run tells us nothing about the submission. LOOM marks the evaluation as invalid and records the cause separately from solver errors.

\paragraph{Extending the task repertoire.}
If the environment already meets execution requirements, adding a task type requires only an adapter. For code review, the adapter could ask a solver to identify an interface contract violated by a change and supply a reproducer. The evaluator would run the same case before and after the change to establish whether the defect appears only afterward.

\paragraph{Beyond software engineering.}
Desktop and cross-application tasks also require restoring and verifying application state. Consider sharing an email attachment with a named recipient in read-only mode. The environment must restore the original messages, files, and permissions. The evaluator must check the file contents, confirm that the recipient can read but cannot edit the file, and verify that everyone else's permissions remain unchanged.

\clearpage
\bodytype{10.2}{13.7}
\begingroup\setlength{\intextsep}{5.5pt plus 1pt minus 1pt}
\captionsetup{skip=4pt}
\section{Evaluation and Benchmarks}
\subsection{Public Benchmarks and Capability Coverage}
The seven public benchmarks cover five types of software engineering tasks. SWE-bench Verified, SWE-bench Multilingual, and SWE-bench Pro V2~\refs{\refkey{2310.06770}{1}, \refkey{2509.16941}{6}} assess bug repair. DeepSWE~\refs{\refkey{2607.07946}{16}}, Terminal-Bench 2.1~\refs{\href{https://tbench.ai/news/terminal-bench-2-1}{29}}, ProgramBench~\refs{\refkey{2605.03546}{20}}, and NL2Repo-Bench~\refs{\refkey{2512.12730}{21}} assess feature development, terminal operations, program reconstruction, and building a repository from a specification, respectively.

A patch can pass existing tests without showing that its author can write a regression test that fails before the fix and passes afterward. We designed the multilingual LoomBench to assess test engineering, repository refactoring, and the other capabilities in Table~\ref{tab:cases} separately.

\subsection{Constructing LoomBench}
We use the same synthesis process as for training (Section~3.3). We audit and deduplicate delivered tasks from held-out repository families, then sample by task type (Figure~\ref{fig:holdout}).

\art{1}{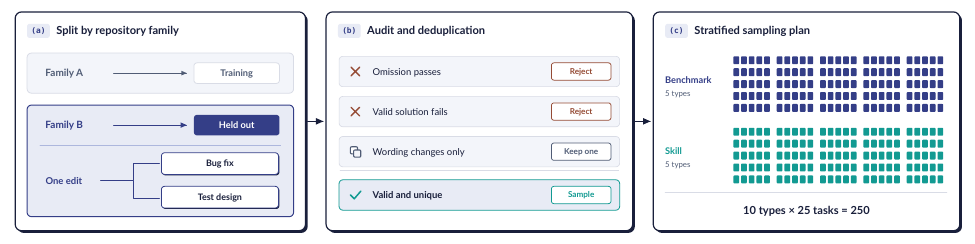}{\textbf{Selecting tasks for LoomBench.} All tasks in held-out families remain excluded from training, including those omitted from the benchmark. Each row on the right represents a task type and each cell a task.}{fig:holdout}

\paragraph{Separating repository families.}
A repair patch in training can reveal which boundary case a regression test for the same bug should target at evaluation time. Before collecting training trajectories, we group repositories of common origin and their associated changes into families. We exclude held-out families from training, adapter development, and model selection. We also exclude all repositories used as examples in this report from LoomBench.

\paragraph{Independent auditing and deduplication.}
An auditor infers the completion criteria from the instructions and initial workspace, then compares them with the hidden verifier. We exclude tasks that accept a critical omission or reject an equivalent valid solution. For partial credit, a submission that omits a feature must receive no credit for it. We keep only one task when the objective and criteria coincide and only the wording or examples differ.

\paragraph{Stratified sampling.}
We target 25 tasks per type, for 250 in total (Table~\ref{tab:loombench}), so that high-volume categories do not dominate the evaluation. Within each type we follow the adapter's subtype proportions and prioritize coverage of different families and languages. We select tasks without using responses from the models under evaluation.

\begin{table}[H]
\centering
\caption{\textbf{LoomBench composition and metrics.} Counts are sampling targets. We compute each metric separately by task type.}
\label{tab:loombench}
\begingroup\bodytype{9.15}{11.4}
\setlength{\tabcolsep}{4pt}\setlength{\aboverulesep}{0pt}\setlength{\belowrulesep}{0pt}
\renewcommand{\arraystretch}{1.2}
\begin{tabularx}{\linewidth}{>{\raggedright\arraybackslash}p{.14\linewidth} >{\raggedright\arraybackslash}X c c r}
\rowcolor{nmink}\textcolor{white}{\textbf{Basis}}&\textcolor{white}{\textbf{Task types}} &\textcolor{white}{\textbf{Quota}}&\textcolor{white}{\textbf{Subtotal}}&\textcolor{white}{\textbf{Metric}}\\
\textcolor{nmprimary}{Benchmarks} & Bug repair, feature development, terminal operations & 3 $\times$ 25 & 75 & Solve rate \\
\rowcolor{nmindigo50} \textcolor{nmprimary}{Benchmarks} & Program reconstruction, building from a specification & 2 $\times$ 25 & 50 & Mean score \\
\arrayrulecolor{nmline}\midrule\arrayrulecolor{nmink}\rowcolor{nmchartb!5!white}
\textcolor{nmchartb!55!nmink}{Engineering skills} & Refactoring, dependency and platform migration, CI and quality gates, test engineering, environment and build repair & 5 $\times$ 25 & 125 & Solve rate \\
\arrayrulecolor{nmline}\midrule\arrayrulecolor{nmink}
\textbf{Total} & Ten task types & \textbf{10 $\times$ 25} & \textbf{250} & Macro-average\\
\bottomrule
\end{tabularx}
\endgroup
\end{table}

\paragraph{Scoring.}
We fix the tasks, initial workspaces, and verifier versions before evaluation. For reconstruction and generation from specifications, we average scores on a 0--100 scale. For each of the other eight types we report the number and percentage solved. The LoomBench score is the unweighted mean of the ten scores.
\endgroup

\clearpage
\bodytype{10.2}{13.8}
\begingroup
\setlength{\intextsep}{6.5pt plus 1pt minus 1pt}
\newcommand{\thD}[1]{\textbf{\textcolor{white}{#1}}}
\newcommand{\subtablefont}{\linespread{1.0}\fontsize{9.15}{12.3}\selectfont\setlength{\tabcolsep}{6pt}\setlength{\aboverulesep}{0pt}\setlength{\belowrulesep}{0pt}\renewcommand{\arraystretch}{1.36}}
\captionsetup{skip=4pt}
\section{Experiments}
\phantomsection
\addcontentsline{toc}{subsection}{Environment construction}
\subsection*{Environment construction}
We selected 1,000 repositories to compare how far back two images could build successive revisions of the same repository. The latest-only image prepares dependencies for the most recent commit. Super Docker also prefetches resources for a representative commit from each dependency group.

Starting at the latest commit, we sampled the mainline at monthly intervals and built each sampled commit offline in both images. Each replay allowed 1,200 seconds for environment restoration and the build. We recorded test outcomes separately. Deduplicating the 25,000 samples from months~0 through~24 by repository and commit yielded 15,691 distinct revisions and a total of 31,382 replays.

\art{1}{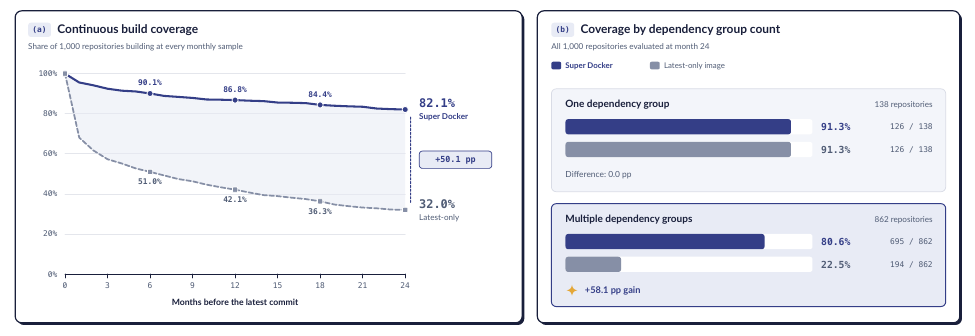}{\textbf{Continuous build coverage across revisions.} The panels show all 1,000 repositories (left) and results by dependency group count (right). Month~24 uses the earliest mainline commit within 730 days, a median span of 710.9 days.}{fig:env5}

A repository counts toward continuous coverage at a given month only if every sampled revision from the latest commit through that month builds successfully. At 12 months, coverage was 86.8\% for Super Docker and 42.1\% for the latest-only image. At month~24, the corresponding values were \textbf{82.1\%} and \textbf{32.0\%}, a gap of \textbf{50.1 percentage points} (Figure~\ref{fig:env5}a).

Both images covered 91.3\% of the 138 repositories with one dependency group. Of the 862 with multiple groups, 695 built through month~24 with Super Docker, up from 194 (Figure~\ref{fig:env5}b).

\begin{table}[H]
\centering
\caption{\textbf{Continuous coverage at month~24 by ecosystem.} Differences in percentage points (pp) use unrounded proportions.}
\label{tab:env_ecosystems}
\begingroup\subtablefont\setlength{\tabcolsep}{6.5pt}\renewcommand{\arraystretch}{1.12}
\begin{tabularx}{\linewidth}{>{\raggedright\arraybackslash}Xrrrr}
\rowcolor{nmink} \thD{Ecosystem} & \thD{Repositories} & \thD{Super Docker} & \thD{Latest-only image} & \thD{Difference (pp)}\\
Ruby & 141 & 115 (81.6\%) & 23 (16.3\%) & 65.2\\
\rowcolor{nmindigo50}Go & 138 & 127 (92.0\%) & 46 (33.3\%) & 58.7\\
Python & 136 & 120 (88.2\%) & 85 (62.5\%) & 25.7\\
\rowcolor{nmindigo50}PHP & 133 & 122 (91.7\%) & 25 (18.8\%) & 72.9\\
Rust & 128 & 100 (78.1\%) & 23 (18.0\%) & 60.2\\
\rowcolor{nmindigo50}C/C++ & 115 & 97 (84.3\%) & 96 (83.5\%) & 0.9\\
JVM & 91 & 53 (58.2\%) & 8 (8.8\%) & 49.5\\
\rowcolor{nmindigo50}Node.js & 69 & 60 (87.0\%) & 11 (15.9\%) & 71.0\\
.NET & 49 & 27 (55.1\%) & 3 (6.1\%) & 49.0\\
\arrayrulecolor{nmindigo300}\midrule\arrayrulecolor{nmink}
\rowcolor{nmindigo100}\textbf{Total} & \textbf{1,000} & \textbf{821 (82.1\%)} & \textbf{320 (32.0\%)} & \textbf{50.1}\\
\bottomrule
\end{tabularx}
\endgroup
\end{table}

The small gap for C/C++ (Table~\ref{tab:env_ecosystems}) is consistent with both images using the same base image and similar compilers and system libraries. If older code still builds with these tools, the latest-only image suffices and prefetching adds little.
\clearpage
\bodytype{10.4}{14.25}
Of the 1,000 repositories, 717 produced a working Super Docker image on the first attempt. Another 164 first succeeded on the second attempt and 65 on the third. In total, \textbf{94.6\%} had a working image within three rounds. The mean number of rounds to first success was 1.52 across all 1,000 repositories.

Of the 283 repositories whose first build failed, 277 underwent recipe changes before the first successful build. For \texttt{qoi}, the agent used compiler logs to identify missing headers, added them, and succeeded on the second attempt. For \texttt{GameNetworkingSockets}, the agent first corrected the submodule download procedure. Logs from the second attempt revealed a missing Protobuf dependency. Installing it enabled the third build to succeed.

\art{1}{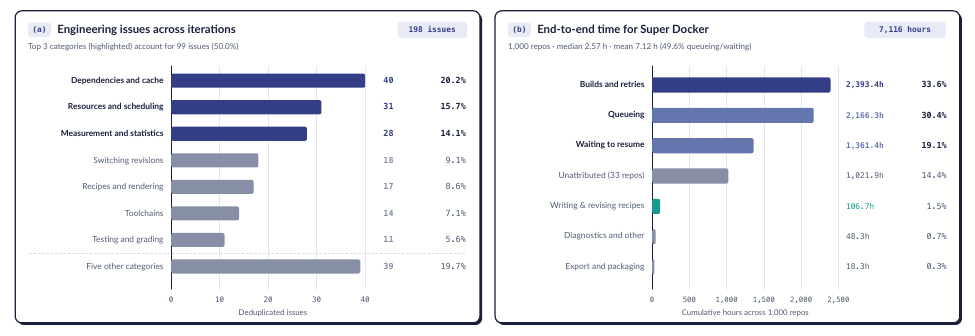}{\textbf{Engineering issues and end-to-end time for environment construction.} The left panel groups 198 deduplicated issues by primary cause. One issue can affect several repositories. The right panel sums elapsed time from agent launch to local packaging across 1,000 repositories. We list 33 repositories without stage records separately. Concurrent builds make this sum different from the elapsed time for the whole batch.}{fig:envops5}

Dependencies and caching, resources and scheduling, and measurement and statistics accounted for half of the issues (Figure~\ref{fig:envops5}a). Queueing and waiting to resume after interruptions accounted for 49.6\% of total elapsed time, builds and retries for 33.6\%, and separately measured recipe writing and revision for 1.5\% (Figure~\ref{fig:envops5}b).

In per-repository scheduling, different repositories run in parallel while commits within a repository run sequentially. Once the remaining commits concentrate in a few repositories, some execution slots fall idle. A shared pool can run isolated commits from the same repository in parallel. We compared the policies at two batch sizes to test whether shared scheduling still shortens replay as the number of repositories increases.

We selected 36 repositories from each of nine ecosystems and sampled 1,292 historical commits, stratifying by mainline commit count. We divided the 324 repositories into 36 batches with one repository per ecosystem. We also selected 100 of these repositories and combined their 402 commits in one batch. Each batch used four execution slots. Both policies replayed the same images and commits offline twice, reversing the execution order in the second round. We timed each batch and compared build outcomes and test status for each commit (Table~\ref{tab:pool}).

\begin{table}[H]
\centering
\caption{\textbf{Replay time by batch size.} Times are mean minutes per batch per round. Dashes indicate that the two rounds of paired replays are incomplete.}
\label{tab:pool}
\begingroup\subtablefont\setlength{\tabcolsep}{4pt}\renewcommand{\arraystretch}{1.2}
\begin{tabularx}{\linewidth}{>{\raggedright\arraybackslash}Xrrrrrr}
\rowcolor{nmink} \thD{Repos per batch} & \thD{Batches} & \thD{Repos} & \thD{Commits per round} & \thD{Per repo} & \thD{Shared} & \thD{Reduction}\\
9 & 36 & 324 & 1,292 & — & — & —\\
\rowcolor{nmindigo50}100 & 1 & 100 & 402 & — & — & —\\
\bottomrule
\end{tabularx}
\endgroup
\end{table}

Of the 717 repositories that succeeded on the first attempt, 116 received image updates in later rounds. Including updates, the delivered image required 1.78 rounds on average. For the final build alone, median times per repository were 38.6 minutes for Super Docker and 16.3 minutes for the latest-only image. Mean times were 112.3 and 23.9 minutes, respectively. Super Docker archives totaled 747.38~GB, an 18.8\% increase over 629.06~GB.

From agent launch to local packaging, median elapsed time per repository was \textbf{2.57 hours} and the mean was \textbf{7.12 hours}. The slowest 10\% accounted for 45.6\% of the total. Based on recorded usage, DeepSeek V4.1 Flash calls to write and revise recipes for 1,000 repositories cost approximately \textbf{\$67} in total, with a median of \$0.04 and a mean of \$0.067 per repository.
\endgroup

\newgeometry{left=19mm,right=19mm,top=21mm,bottom=19mm,headheight=14pt,headsep=4mm,footskip=9.5mm}
\linespread{1.00}
\setlength{\parskip}{1.8pt}
\captionsetup{font=small,skip=2.5pt}
\setlength{\intextsep}{5pt}
\bodytype{9.9}{12.5}
\phantomsection
\addcontentsline{toc}{subsection}{Task synthesis}
\subsection*{Task synthesis}
LOOM synthesized and delivered \textbf{1,284 tasks} from 358 repositories, covering ten task types and nine programming languages. All tasks shared the same synthesis process, with completion criteria supplied by the corresponding adapter. DeepSeek V4.1 Flash served as author, reviewer, and independent solver in separate sessions.

\inlinehead{Author and reviewer iterations}A review round begins when the author submits a design or implementation and ends with the reviewer's decision. Each task averaged \textbf{1.50 design reviews and 4.93 implementation reviews}. During implementation we count a trial each time a version completes independent solving and regrading. The 1,284 tasks underwent 2,045 trials, or \textbf{1.59 per task}. Across all ten categories, 355 tasks (27.6\%) went through another trial after revision, averaging 3.14 trials each.

The Echo migration required moving the warehouse service from v4 to v5 without changing its external behavior. At the first design review, two valid implementations reproduced the original responses on all 33 requests but failed checks on a function's return type and the dependency directory layout, respectively. The author relaxed the type constraint and checked the dependency files actually used. The revised design passed the second review.

Matching responses alone could not establish that the migration was complete. At the first implementation review, the reviewer constructed a service that initialized Echo~v5 at startup but routed no requests through it. It passed all 43 checks. The author explicitly required Echo~v5 to handle requests and added a runtime check. After a successful second review, the first solver trial passed all 44 checks.

The author then added checks for routing, parameter binding, and response generation. A service that migrated only the health endpoint passed all 47 checks. Extending the checks to business routes ruled it out but also rejected a valid solution that merely renamed a route parameter. The author retained the route structure check while allowing alternative names. The two implementations passed 46 and 47 checks, respectively, and the revised task returned to trial. The task required two design reviews, eleven implementation reviews, and four trials.

\inlinehead{Independent solutions}We studied applicability across tasks without filtering by difficulty. DeepSeek Flash worked offline from the prompt and initial workspace alone. Of the first valid submissions for the delivered versions, \textbf{1,197 (93.2\%)} passed every check and 87 fell short. The first Echo solution passed 46 of 47 checks. For a request with a mixed-case media type in its header, the new service created an order that the old service rejected. Regrading reproduced the discrepancy.

\inlinehead{Time to delivery}We followed 815 consecutive registrations from a batch of 1,733 for 15.4 to 27.6 hours each. Time from registration to readback verification at publication includes queueing, revision, trials, and release. Within 15 hours, 357 tasks (43.8\%) reached delivery. The 378 observed deliveries took \textbf{6.52 hours} on average.

\art{1}{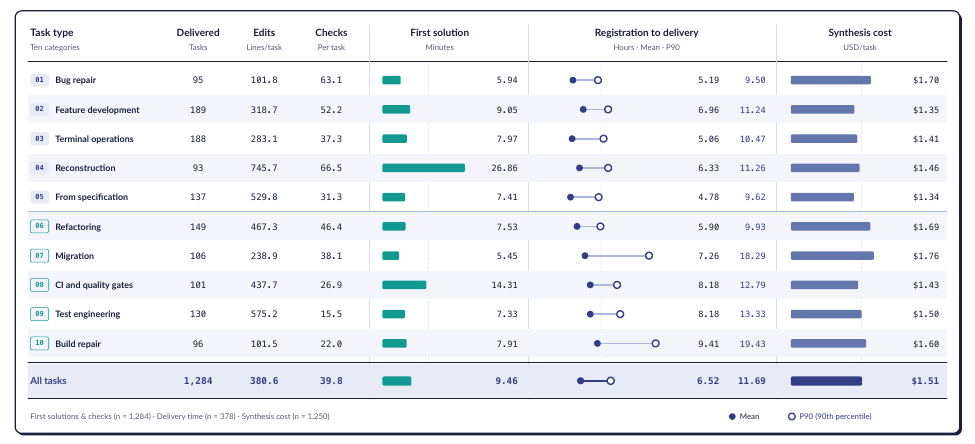}{\textbf{First submissions, delivery time, and synthesis cost by task type.} Lines count additions and deletions in source, scripts, and configuration files. Delivery times cover observed deliveries. Costs cover author and reviewer calls. Entries are per-task means except for task counts and the 90th percentile (P90) of delivery time.}{fig:tasks}

First submissions for reconstruction changed 745.7 lines on average, 7.3 times the 101.5 lines for environment and build repair. The respective mean solution times were 26.86 and 7.91 minutes (Figure~\ref{fig:tasks}). Despite these differences, the two types averaged similar numbers of implementation reviews, 4.99 and 5.15 per task.

\inlinehead{Model costs}For the 1,250 delivered tasks with usage records, author and reviewer calls averaged \textbf{\$1.51 per task}. Category means ranged from \$1.34 to \$1.76. Including solver trials raised the mean to \textbf{\$1.57}. At this task mix and usage, model calls cost about \textbf{\$1,573 per thousand delivered tasks}, excluding computation, storage, and undelivered attempts.

\clearpage
\bodytype{9.7}{12.05}
\setlength{\intextsep}{3.5pt}\setlength{\parskip}{1.4pt}
\captionsetup{font=small,skip=2pt}
\phantomsection
\addcontentsline{toc}{subsection}{Evaluation and training outcomes}
\subsection*{Evaluation and training outcomes}
We plan to fine-tune Qwen3.6-27B on all ten task types. Of 1,396 submissions, \textbf{1,304 trajectories} across \textbf{1,197 tasks} passed every check twice. Training counts will exclude held-out families and duplicates.

\inlinehead{Public benchmarks}Three SWE-bench variants account for 74.1\% of the 1,946 tasks. We will compare each benchmark before and after tuning with identical tasks, agent frameworks, tool access, and budgets per task (Table~\ref{tab:pub}).

\begin{table}[H]
\centering
\caption{\textbf{Seven public benchmarks and LoomBench.} We will recheck the first seven historical 27B scores under matched conditions before computing gains. The LoomBench count is a target. Qwen2.5-72B-Instruct is a reference. Dashes mark pending scores.}\label{tab:pub}
\includegraphics[width=\linewidth]{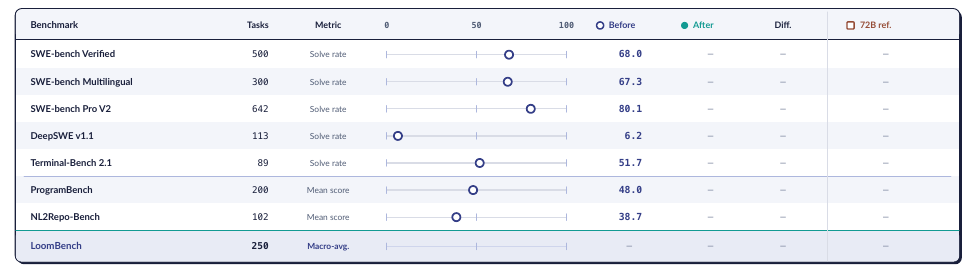}
\end{table}

\inlinehead{LoomBench}Of 1,197 candidates, 545 (45.5\%) test five skills the public benchmarks do not isolate. We will compare paired results on held-out tasks and report ten scores and their unweighted mean (Figure~\ref{fig:loom}).

\art{1}{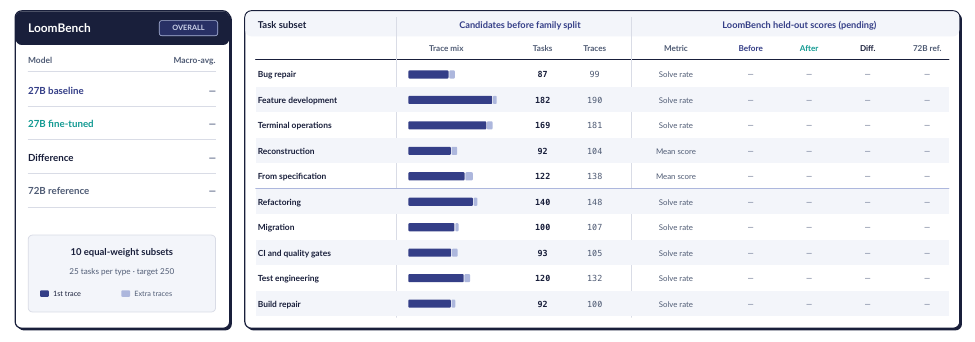}{\textbf{LoomBench scores.} Before the family split, dark indigo counts one trajectory per task and light indigo counts additional trajectories. Held-out scores on the right use solve rates (\%) or mean scores on a 0--100 scale.}{fig:loom}

\inlinehead{Training progress}We will track 50 fixed tasks per public benchmark. LoomBench is reserved for the base model and a prespecified final checkpoint and plays no role in model selection.

\art{1}{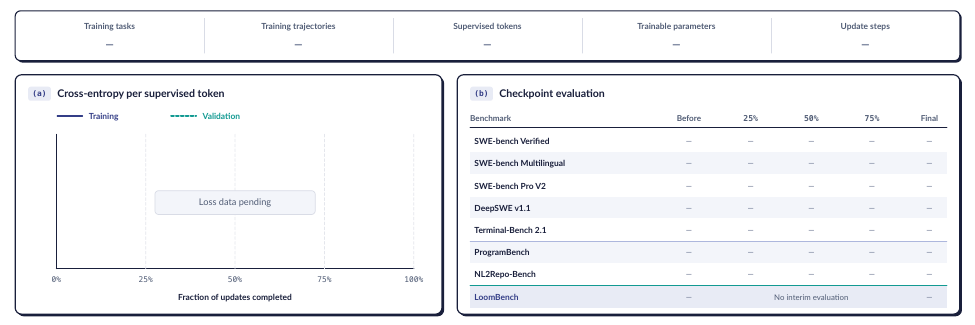}{\textbf{Fine-tuning and checkpoint evaluation.} Validation holds out families within the training partition. The first seven rows use 350 fixed tasks. The last reports the LoomBench mean. Blanks and dashes denote pending measurements.}{fig:progress}

\clearpage
\bodytype{10}{13.05}
\hypersetup{urlcolor=nmink,linkcolor=nmprimary}
\section{Discussion and Conclusion}\label{sec:conclusion}
LOOM gives different engineering tasks a common starting point in a reproducible repository revision. All task types share the same synthesis and verification procedures, while evaluation adapters specify their completion criteria. Across 1,000 paired repositories, Super Docker raised continuous build coverage through month~24 from 32.0\% to 82.1\% with an 18.8\% increase in archive size. The shared synthesis infrastructure delivered 1,284 verifiable tasks across 358 repositories and ten engineering capabilities.

LoomBench holds out repository families to assess whether models can meet similar engineering requirements in unseen projects. This split reduces leakage through shared code ancestry. However, training and evaluation tasks still use the same adapters. If a criterion omits a critical behavior, the same error may pass in both settings. Seven public benchmarks provide independent tasks and graders for five capabilities. For the other five, independent audits are especially important to ensure that verifiers reject incomplete implementations while accepting different valid solutions.

We plan to probe capability boundaries with pairs of tasks that differ in a single constraint. For example, two tasks starting from the same revision might require an API to accept a new request format. One also requires compatibility with older clients. If a model reliably supports the new format but repeatedly breaks backward compatibility, we will inspect the environment and verifier and repeat the comparison in other repositories. Subsequent synthesis can then target the specific engineering constraints that remain difficult across these replications.

\phantomsection
\addcontentsline{toc}{section}{References}
\section*{References}
\begingroup
\setlength{\parskip}{1.35bp}
\fontsize{8.85bp}{10.95bp}\selectfont
\setlength{\parindent}{0pt}
\newcommand{\refentry}[6]{\par\noindent\makebox[23bp][l]{\textcolor{nmprimary}{\sffamily\bfseries [#1]}}%
\parbox[t]{\dimexpr\linewidth-108bp\relax}{\raggedright\bfseries #2\mdseries{} (#3). \href{#5}{#4}\strut}%
\hfill\makebox[78bp][r]{\href{#5}{\textcolor{nmmuted}{\sffamily\fontsize{7.95bp}{8.25bp}\selectfont #6}}}\par}
\refentry{1}{Jimenez et al.}{2023}{SWE-bench: Can Language Models Resolve Real-World GitHub Issues?}{https://arxiv.org/abs/2310.06770}{arXiv 2310.06770}
\refentry{2}{Badertdinov et al.}{2025}{SWE-rebench: An Automated Pipeline for Task Collection and Decontaminated Evaluation of Software Engineering Agents.}{https://arxiv.org/abs/2505.20411}{arXiv 2505.20411}
\refentry{3}{Yang et al.}{2025}{SWE-smith: Scaling Data for Software Engineering Agents.}{https://arxiv.org/abs/2504.21798}{arXiv 2504.21798}
\refentry{4}{Pan et al.}{2024}{Training Software Engineering Agents and Verifiers with SWE-Gym.}{https://arxiv.org/abs/2412.21139}{arXiv 2412.21139}
\refentry{5}{Zan et al.}{2025}{Multi-SWE-bench: A Multilingual Benchmark for Issue Resolving.}{https://arxiv.org/abs/2504.02605}{arXiv 2504.02605}
\refentry{6}{Deng et al.}{2025}{SWE-Bench Pro: Can AI Agents Solve Long-Horizon Software Engineering Tasks?}{https://arxiv.org/abs/2509.16941}{arXiv 2509.16941}
\refentry{7}{Badertdinov et al.}{2026}{SWE-rebench V2: Language-Agnostic SWE Task Collection at Scale.}{https://arxiv.org/abs/2602.23866}{arXiv 2602.23866}
\refentry{8}{Zhao et al.}{2026}{Immersion in the GitHub Universe: Scaling Coding Agents to Mastery.}{https://arxiv.org/abs/2602.09892}{arXiv 2602.09892}
\refentry{9}{Chen et al.}{2026}{SWE-Universe: Scale Real-World Verifiable Environments to Millions.}{https://arxiv.org/abs/2602.02361}{arXiv 2602.02361}
\refentry{10}{Hu et al.}{2025}{Repo2Run: Automated Building Executable Environment for Code Repository at Scale.}{https://arxiv.org/abs/2502.13681}{arXiv 2502.13681}
\refentry{11}{Guo et al.}{2025}{SWE-Factory: Your Automated Factory for Issue Resolution Training Data and Evaluation Benchmarks.}{https://arxiv.org/abs/2506.10954}{arXiv 2506.10954}
\refentry{12}{Fu et al.}{2026}{daVinci-Env: Open SWE Environment Synthesis at Scale.}{https://arxiv.org/abs/2603.13023}{arXiv 2603.13023}
\refentry{13}{Jain et al.}{2025}{R2E-Gym: Procedural Environments and Hybrid Verifiers for Scaling Open-Weights SWE Agents.}{https://arxiv.org/abs/2504.07164}{arXiv 2504.07164}
\refentry{14}{Du et al.}{2025}{SWE-Dev: Evaluating and Training Autonomous Feature-Driven Software Development.}{https://arxiv.org/abs/2505.16975}{arXiv 2505.16975}
\refentry{15}{Zhou et al.}{2026}{FeatureBench: Benchmarking Agentic Coding for Complex Feature Development.}{https://arxiv.org/abs/2602.10975}{arXiv 2602.10975}
\refentry{16}{Huang et al.}{2026}{DeepSWE: Measuring Frontier Coding Agents on Original, Long-Horizon Engineering Tasks.}{https://arxiv.org/abs/2607.07946}{arXiv 2607.07946}
\refentry{17}{Merrill et al.}{2026}{Terminal-Bench: Benchmarking Agents on Hard, Realistic Tasks in Command Line Interfaces.}{https://arxiv.org/abs/2601.11868}{arXiv 2601.11868}
\refentry{18}{Pi et al.}{2026}{On Data Engineering for Scaling LLM Terminal Capabilities.}{https://arxiv.org/abs/2602.21193}{arXiv 2602.21193}
\refentry{19}{Gandhi et al.}{2026}{Endless Terminals: Scaling RL Environments for Terminal Agents.}{https://arxiv.org/abs/2601.16443}{arXiv 2601.16443}
\refentry{20}{Yang et al.}{2026}{ProgramBench: Can Language Models Rebuild Programs From Scratch?}{https://arxiv.org/abs/2605.03546}{arXiv 2605.03546}
\refentry{21}{Ding et al.}{2025}{NL2Repo-Bench: Towards Long-Horizon Repository Generation Evaluation of Coding Agents.}{https://arxiv.org/abs/2512.12730}{arXiv 2512.12730}
\refentry{22}{Zhao et al.}{2024}{Commit0: Library Generation from Scratch.}{https://arxiv.org/abs/2412.01769}{arXiv 2412.01769}
\refentry{23}{Aleithan et al.}{2024}{SWE-Bench+: Enhanced Coding Benchmark for LLMs.}{https://arxiv.org/abs/2410.06992}{arXiv 2410.06992}
\refentry{24}{Wang et al.}{2025}{Are \textquotedblleft Solved Issues\textquotedblright{} in SWE-bench Really Solved Correctly? An Empirical Study.}{https://arxiv.org/abs/2503.15223}{arXiv 2503.15223}
\refentry{25}{Yu et al.}{2025}{UTBoost: Rigorous Evaluation of Coding Agents on SWE-Bench.}{https://arxiv.org/abs/2506.09289}{arXiv 2506.09289}
\refentry{26}{Epoch AI}{2026}{Benchmark Review: SWE-Bench Pro.}{https://epoch.ai/benchmarks/swe-bench-pro/review}{epoch.ai}
\refentry{27}{Bercovich et al.}{2026}{Terminal Wrench: A Dataset of 331 Reward-Hackable Environments and 3,632 Exploit Trajectories.}{https://arxiv.org/abs/2604.17596}{arXiv 2604.17596}
\refentry{28}{Zhong et al.}{2026}{Hardening Agent Benchmarks with Adversarial Hacker-Fixer Loops.}{https://arxiv.org/abs/2606.08960}{arXiv 2606.08960}
\refentry{29}{Terminal-Bench}{2026}{Terminal-Bench 2.1.}{https://tbench.ai/news/terminal-bench-2-1}{tbench.ai}

\endgroup

\end{document}